\documentclass[a4paper,11pt]{article}
\pdfoutput=1
\usepackage{preprint}
\newcommand{\nSeven}{26}
\newcommand{\nDrawn}{132}
\newcommand{\diffSeven}{2\times10^{-4}}
\newcommand{\setMassRatio}{1.2}
\newcommand{\setXthree}{0.4}
\newcommand{\setZsix}{0.45}
\newcommand{\setPhase}{1.1}
\newcommand{\setStep}{0.7}
\newcommand{\setNodes}{28}
\newcommand{\setRatio}{4}
\newcommand{\setEnergy}{10^6}
\newcommand{\ang}[2]{\langle #1\,#2\rangle}
\newcommand{\T}{\perp}
\newcommand{\av}[1]{\overline{#1}}
\renewcommand{\Re}{\operatorname{Re}}

\hypersetup{pdftitle={Double discontinuity of planar two-loop QCD amplitudes at a large rapidity gap},pdfauthor={Alex Prygarin, Claudelle Capasia Madjuogang Sandeu, Karam Shekh Yusuf}}

\title{Double discontinuity of planar two-loop QCD amplitudes at a large rapidity gap}

\author[a]{Alex Prygarin \and Claudelle Capasia Madjuogang Sandeu \and Karam Shekh Yusuf}
\affiliation[a]{Department of Physics, Ariel University, Ariel 40700, Israel}
\emailAdd{alexanderp@ariel.ac.il (corresponding author: Alex Prygarin)}

\abstract{%
We derive the first correction to the independence of two scatterings separated by a large rapidity gap in planar two-loop QCD\@.
We consider maximally helicity-violating amplitudes for six or more gluons, with the scatterings inside an incoming and an outgoing cluster of positive-helicity gluons.
The correction, extracted from the double discontinuity of the logarithm of the amplitude, falls exponentially with the gap, and each cluster enters through a single transverse vector between two directions, however many gluons it contains.
One scattering can produce a pair of soft partons that the other absorbs, and the first coefficient of the beta function enters through the sum over possible gluon splittings into such pairs.
This coefficient vanishes in maximally supersymmetric Yang-Mills theory, but in three-color QCD with up to seven massless flavors its contribution outweighs the supersymmetric value and reverses the sign of the real part.
Known analytic results for these six-gluon QCD amplitudes give only the supersymmetric value of this correction and miss the sign reversal.
The first correction depends on which partons the theory contains, although only gluons scatter in the clusters.
}

\begin{document}
\maketitle

\section{Introduction}
\label{sec:intro}

At high energy, particles on opposite sides of a large rapidity gap scatter independently at leading power for color octet exchange without a Regge cut.
One Reggeized gluon connects the scatterings to leading logarithmic accuracy~\cite{Kuraev:1976ge} and, for the real part of QCD amplitudes, to next-to-leading logarithmic accuracy~\cite{Fadin:2006bj}.
Correlations begin with corrections that fall as inverse powers of energy at fixed perturbative order.
Such corrections are known for four-particle amplitudes~\cite{Bruser:2018jnc,Penin:2019xql} and the nonplanar part of a two-loop five-particle amplitude~\cite{Chicherin:2018yne}.

We consider color octet exchange among at least six gluons and keep their number fixed.
An incoming gluon produces an outgoing cluster of gluons close in rapidity, while across the gap an incoming cluster produces one outgoing gluon (quasi-multi-Regge kinematics~\cite{Fadin:1989kf}).
Since gluons within each cluster scatter among themselves, the two scatterings can be correlated.
We study this correlation through the double discontinuity of the logarithm of the amplitude.

Discontinuities in the energies inside the clusters select scattering in the incoming cluster before the exchange and in the outgoing cluster afterward.
In four dimensions the double discontinuity thus begins at two loops.
The energies inside the incoming cluster have no gluon in common with those inside the outgoing cluster.
The Steinmann relations therefore allow a simultaneous discontinuity in these energies (see Ref.~\cite{Fadin:2025tez} for a study of simultaneous discontinuities of multiparticle amplitudes).

The clusters are correlated at leading power only if there is a Regge cut in the middle channel, that of the momentum crossing the gap.
Such cuts occur for certain energy signs in planar multi-Regge amplitudes with at least six particles~\cite{Bartels:2008ce,Abreu:2024xoh}, but none occurs here.
Through two loops the planar correlation thus starts at the first power in the inverse exponential of the gap.
In this paper we compute this power in planar two-loop QCD for arbitrary cluster sizes from intermediate states on the unitarity cuts of both clusters.

Known results for six or more gluons do not give the term at this power that is proportional to the first coefficient of the beta function.
Numerical values of the planar two-loop six-gluon QCD amplitudes have been published for two sets of momenta, neither of which has a large gap~\cite{Liu:2026mcj}.
The two-loop six-gluon double discontinuity in maximally supersymmetric Yang-Mills theory (planar $\mathcal N=4$), where the beta function vanishes, has been known at any gap since 2011~\cite{Gaiotto:2011dt}.
In this theory the two-loop symbol is known for arbitrarily many gluons with two negative helicities~\cite{Caron-Huot:2011zgw}.
It lists the arguments of the logarithms in the order of integration and fixes the dependence on the momenta up to terms with factors such as $\pi$.
Each integration with respect to one of these logarithms adds one unit of weight, so a logarithm has weight one and a dilogarithm, itself an integral of a logarithm, has weight two.
We assign weight one to $\pi$ and add the weights of the factors in a product.
At two loops every term in the infrared-finite part of these amplitudes has the maximal weight of four.
For the same helicities only some terms in the infrared-finite part of the planar QCD amplitudes have this weight.
The symbols of these terms are known for six gluons, assuming the conjectured rational factors that multiply the functions of weight four~\cite{Carrolo:2025agz,Carrolo:2026qpu}.
The beta function term has lower weight and is therefore absent from these symbols.

Two of the authors studied the Regge cut in planar QCD~\cite{PrygarinSandeu:2026}, where the running coupling mixes conformal spins at leading power.
Here we consider the region without this cut.

In Sec.~\ref{sec:clusters} we define the clusters and the double discontinuity and give our result.
Sections~\ref{sec:pair} and~\ref{sec:other} sum intermediate states with and without a pair of partons common to both clusters.
In Sec.~\ref{sec:comparison} we compare with two published two-loop amplitudes.

Helicities, counted as outgoing, are positive inside the clusters and negative for the two gluons outside.
We find that the double discontinuity is zero at leading power, and in this sense the two scatterings are independent.
At the first power their correlation is fixed by one complex number for each cluster.
Rapidity and azimuth specify a direction, which we write as a complex number.
The number of a cluster is the direction of the exchanged momentum in the cluster rest frame minus the direction of the gluon next to the gap in the color order.
At the first power the double discontinuity in the maximally supersymmetric theory equals twice the real part of the product of the two numbers, with the number of the outgoing cluster complex conjugated.
The QCD double discontinuity at this power is the supersymmetric value minus the same complex product times the first coefficient of the beta function divided by the number of colors.
The term we subtract comes from a pair of partons common to both clusters.
In the planar limit the real part of this term, evaluated for three colors and up to seven massless flavors, has the same sign as the supersymmetric value and a larger modulus wherever that value is nonzero.
Whatever the cluster sizes, the real part of the QCD double discontinuity at the first power therefore has the opposite sign.

\section{Two clusters of gluons and the double discontinuity}
\label{sec:clusters}

We specify the process and define the double discontinuity $D$, which isolates the contribution from scattering inside both clusters.
One complex number per cluster suffices to give our large-gap result.

\begin{figure}[t]
\centering
\includegraphics[width=\textwidth]{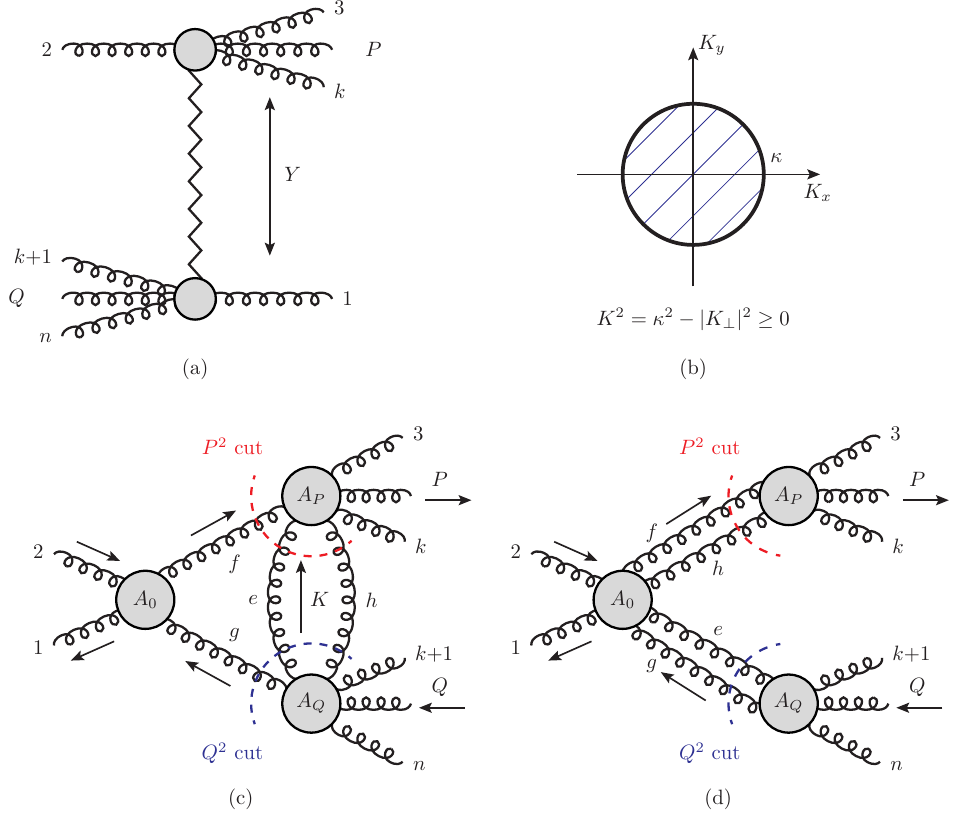}
\caption{%
In (a) gluon~2 produces the outgoing cluster of momentum $P$ and the incoming cluster of momentum $Q$ produces gluon~1.
The zigzag line denotes the exchange across the rapidity gap $Y$.
Panel (b) shows the disk of total transverse momenta $K_\T$ for the two partons common to both clusters in (c).
At a large gap the disk has radius $\kappa$ from~\eqref{eq:common} and the pair has squared mass $K^2=\kappa^2-|K_\T|^2$.
In (c) partons $e$ and $h$ lie on both cuts, $f$ on the red dashed cut in $P^2$ and $g$ on the blue dashed cut in $Q^2$.
Panel (d) has two separate pairs, $f$ and $h$ on the red cut and $g$ and $e$ on the blue cut.
In (c) and (d) lines follow the color order and arrows point along momenta.
The circles in (c) and (d) denote the tree amplitudes $A_P$ and $A_Q$ of the outgoing and incoming clusters and $A_0$ of the exchange.
The clusters of gluons~3 through $k$ and $k+1$ through $n$ have arbitrary size here and two gluons each in Secs.~\ref{sec:pair} and~\ref{sec:other} ($k=4$, $n=6$).
}
\label{fig:states}
\end{figure}

We use light-cone components $p^\pm$ and complex transverse momentum $p_\T=p_x+ip_y$, so that $p^2=p^+p^--|p_\T|^2$.
The helicities in color order are $1^-2^-3^+\cdots n^+$, counted as outgoing, with $n\ge6$.
Gluon~2 has only a plus component and produces the outgoing cluster of gluons~$3,\dots,k$.
Across the gap the incoming cluster of gluons~$k+1,\dots,n$ produces gluon~1, which has only a minus component (Fig.~\ref{fig:states}(a)).
Each cluster contains at least two gluons.
The cluster momenta obey
\begin{equation}
\label{eq:momenta}
P=\sum_{i=3}^{k}p_i,\qquad Q=\sum_{i=k+1}^{n}p_i,\qquad p_2+Q=p_1+P,\qquad P_\T=Q_\T\equiv q.
\end{equation}
The exchanged momentum $P-p_2=Q-p_1$ crosses the gap.
The rapidity gap $Y$ is the smallest rapidity distance between gluons of different clusters.
The color-adjacent gluons~$k$ and $k+1$ are next to the gap in the color order, although another gluon may be closer in rapidity.

Independent scatterings give a product with one factor per cluster, so we take its logarithm to obtain a sum with one term per cluster.
Let $M_n$ be the color-ordered amplitude in $4-2\varepsilon$ dimensions with renormalized coupling.
Its tree amplitude in the notation of App.~\ref{app:spinors} is $T_n=\ang12^4/(\ang12\ang23\cdots\ang n1)$~\cite{Parke:1986gb,Bern:1994zx}.
We omit the tree-level coupling and color factors from both amplitudes and expand
\begin{equation}
\label{eq:log}
\log\frac{M_n}{T_n}=a\,L_1+a^2L_2+O(a^3),\qquad a=\frac{N_c\alpha_s}{4\pi}\,.
\end{equation}

Unitarity separates the scattering inside each cluster from the rest of the amplitude order by order in the coupling (App.~\ref{app:unitarity}).
We denote the amplitudes with and without scattering inside the outgoing cluster by $M_n(+,\cdot)$ and $M_n(-,\cdot)$, respectively.
The second sign distinguishes the same cases for the incoming cluster.
All four amplitudes have the same real momenta and helicities, with $M_n(+,+)$ the physical amplitude.
From the coefficients $L_2(\pm,\pm)$ of $a^2$ in~\eqref{eq:log} we form the double discontinuity
\begin{equation}
\label{eq:dd}
D=\frac{L_2(+,+)-L_2(+,-)-L_2(-,+)+L_2(-,-)}{(2\pi i)^2}\,.
\end{equation}
The double difference vanishes for a sum of functions of the individual scatterings, hence for independent scatterings.
Thus the double discontinuity measures the connected part of the two scatterings.

For two-gluon clusters the signs specify the sides $P^2\pm i0$ and $Q^2\pm i0$ of the cuts, giving the double discontinuity in the squared masses.
Equation~\eqref{eq:unitarity} in App.~\ref{app:unitarity} defines the four amplitudes when a cluster contains three or more gluons.
The minus sign for a cluster puts all its internal energies across their cuts, while those of the other cluster keep their side.
Although $L_2$ has infrared poles in $\varepsilon$, the double discontinuity is finite at a large gap.
We use the pole formula for two incoming massless partons~\cite{Aybat:2006wq} for all incoming gluons.
Each planar pole depends on one invariant of color-adjacent gluons, a negative invariant or an energy inside one cluster, so it cancels in the double difference.
The large-gap result is independent of renormalization scale and scheme (App.~\ref{app:epsilon}).

For our helicities every kind of intermediate state in Secs.~\ref{sec:pair} and~\ref{sec:other} is suppressed by at least $e^{-Y}$ apart from a factor of $Y$ that cancels in the sum.
Only a Regge cut in the middle channel could correlate the scatterings at leading power.
It requires a phase of $U$ in~\eqref{eq:crossratios}, but all four invariants of this cross ratio are negative on all four sides of the cuts.
The known two-loop multi-Regge amplitudes of the maximally supersymmetric theory also have no cut for these signs and this color order~\cite{Bartels:2008ce,Lipatov:2010qf,DelDuca:2018raq}.
The tree amplitude and, up to a factor of the gap, the one-loop logarithm also correlate the clusters at the first power.
The double discontinuity singles out scattering inside both clusters.

The one-loop discontinuity of a cluster depends on the other cluster only through the direction of its color-adjacent parton there (Sec.~\ref{sec:other}).
One complex number specifies this direction.
A gluon of rapidity $y$ and azimuth $\phi$ has direction $p_\T/p^+=p^-/p_\T^*=e^{-y+i\phi}$ relative to gluon~2 and $p_\T/p^-=p^+/p_\T^*=e^{y+i\phi}$ relative to gluon~1.
The space-like exchanged momentum points opposite to gluon~2 in the outgoing cluster rest frame.
We choose a parallel light-like momentum in that frame by adding a multiple of $p_2$ to $P$.
It thus has the same minus and transverse components as the cluster and direction $P^-/q^*$.
The corresponding direction in the incoming cluster rest frame, opposite to gluon~1, is $Q^+/q^*$ relative to gluon~1.
Subtracting the direction of the gluon next to the gap gives the two cluster numbers,
\begin{equation}
\label{eq:numbers}
\delta_P=\frac{P^-}{q^*}-\frac{p_k^-}{p_{k\T}^*},\qquad \delta_Q=\frac{Q^+}{q^*}-\frac{p_{k+1}^+}{p_{k+1\,\T}^*}\,.
\end{equation}
The other gluons enter only through the total momentum of their cluster.

We consider the process of Fig.~\ref{fig:states}(a) at two loops for helicities $1^-2^-3^+\cdots n^+$.
We take massless quarks and the planar limit at fixed ratio $n_f/N_c$ of flavors to colors.
Transverse momenta and rapidity distances inside each cluster stay fixed as $Y\to\infty$.
Both squared cluster masses and the transverse momentum $q$ are nonzero.
We find through the first power
\begin{equation}
\label{eq:main}
D=2\Re\rho-b\,\rho+o(e^{-Y}),\qquad \rho=\delta_P^*\,\delta_Q,\qquad b=\frac{11}{3}-\frac23\,\frac{n_f}{N_c}\,.
\end{equation}
Here $b$ is the first coefficient of the beta function, $\beta_0=11N_c/3-2n_f/3$, divided by the number of colors.
It vanishes in the maximally supersymmetric theory.
Each cluster number decreases exponentially with the magnitude of its cluster's rapidity in the frame where the middle of the gap has zero rapidity.
Thus $\rho$ is of order $e^{-Y}$ and is unchanged by longitudinal boosts, which multiply the two numbers by reciprocal factors.
We show that the correction in~\eqref{eq:main} is smaller than the first power.
It falls as $e^{-2Y}$ in the comparisons of App.~\ref{app:method} with published amplitudes, with the beta function term for four gluons plus a colorless particle and without it for six to eight gluons.

In this section we have given Eq.~\eqref{eq:main} for the double discontinuity of the two clusters through the first power.
A pair of partons common to both clusters contributes $(2-b)\rho$, which includes the entire beta function term.
Scattering inside one cluster changes the direction of its parton next to the gap, a direction on which scattering inside the other cluster depends.
This change of direction gives $\rho^*$, while soft gluons and recoil give $-\rho$.
Adding these terms to the contribution of the common pair gives~\eqref{eq:main}.
In the next section we compute the common pair contribution.

\section{Partons common to both clusters}
\label{sec:pair}

We evaluate the common pair separately because only its contribution to the double discontinuity differs between QCD and the maximally supersymmetric theory at the first power.
Here and in Sec.~\ref{sec:other} we take $P=p_3+p_4$ and $Q=p_5+p_6$ (larger clusters in App.~\ref{app:unitarity}).

By unitarity the discontinuity in the squared mass of either cluster is a sum over the intermediate partons of the scattering inside that cluster.
These partons lie on the mass shell and form the cut.
Thus we sum over states on both cuts for the double discontinuity (App.~\ref{app:unitarity}), much like the sum over cut integrals for the double discontinuity of a single Feynman integral~\cite{Bourjaily:2020wvq,Abreu:2014cla,Gardi:2026zxs}.
In Fig.~\ref{fig:states}(c) the incoming cluster produces a fast parton $g$ and a pair $e$, $h$ with tree amplitude $A_Q$.
The fast parton and gluon~2 exchange momentum across the gap to give gluon~1 and a fast parton $f$ with amplitude $A_0$.
The outgoing fast parton and the pair form the outgoing cluster with amplitude $A_P$, so $P=f+e+h$ and $Q=g+e+h$.
At two loops we have four partons with three tree amplitudes or three partons with a loop in one amplitude.
Three partons give zero at the first power in four dimensions by~\eqref{eq:currents} below.
In $4-2\varepsilon$ dimensions their terms cancel against soft and collinear contributions (App.~\ref{app:epsilon}).
In four dimensions the sum at this power therefore runs over states with four partons,
\begin{equation}
\label{eq:states}
D=\frac{4}{\pi^2}\sum_{\text{states}}\int\prod_{j=1}^{4} d^4\ell_j\,\delta^+(\ell_j^2)\;\delta^4\Bigl(P-\!\!\!\sum_{\text{cut of }P^2}\!\!\!\ell_j\Bigr)\,\delta^4\Bigl(Q-\!\!\!\sum_{\text{cut of }Q^2}\!\!\!\ell_j\Bigr)\Bigl[\frac{A_Q\,A_0\,A_P}{T_6}\Bigr]_{\rm conn}\,,
\end{equation}
where $\ell_j$ are the parton momenta and $\delta^+$ puts each on the mass shell with positive energy.
Common partons enter both momentum delta functions.
The subscript conn on the bracket in~\eqref{eq:states} means that we subtract the product of the two single discontinuities.
Independent scatterings give this product.

The pair has momentum $K=e+h$ and the fast partons $f=P-K$ and $g=Q-K$ are massless.
At a large gap the outgoing mass shell condition fixes the minus component of the pair and the incoming condition its plus component, giving
\begin{equation}
\label{eq:common}
K^-=\frac{P^2}{P^+},\qquad K^+=\frac{Q^2}{Q^-},\qquad K^2=\kappa^2-|K_\T|^2,\qquad \kappa^2=\frac{P^2Q^2}{P^+Q^-}\,.
\end{equation}
Thus $\kappa^2$ is the largest squared mass of the pair.
The condition $K^2\ge0$ confines its transverse momentum to a disk of radius $\kappa$ whose area decreases as $e^{-Y}$ (Fig.~\ref{fig:states}(b)).
A Regge cut in the middle channel instead gives a leading-power contribution over the entire transverse plane.

A massless common gluon with only the two fast partons beside it on the cuts lies on the disk boundary, where $K^2=0$.
In four dimensions this state occurs only in QCD because one of the two cluster amplitudes has at most one gluon of negative helicity.
Such an amplitude requires a loop in QCD and vanishes even with loops in the maximally supersymmetric theory.
By current conservation the contribution of this state vanishes at the first power.
Let $J_P$ and $J_Q$ be the cluster currents for a gluon of momentum $K$.
At a large gap $J_P^-$ and $J_Q^+$ are negligible and the transverse currents are independent of the gluon azimuth.
Current conservation fixes the remaining components.
We denote the mean over this azimuth in four dimensions by an overline and find
\begin{equation}
\label{eq:currents}
\av{J_P\cdot J_Q}=-\frac{K^2}{\kappa^2}\,J_{P\T}\cdot J_{Q\T}\,.
\end{equation}
The scalar product of the transverse currents on the right is Euclidean.
The mean vanishes for the massless gluon even with the loop, whereas a pair has $K^2>0$.
Summing over quark pair states gives the vacuum polarization of the common gluon, and the factor $K^2$ cancels its propagator.

Consider a tree amplitude with four or more partons, external gluons included, and at most one pair of partons that are not gluons.
It vanishes unless at least two partons have each helicity, counted as outgoing.
For our external gluons this rule fixes all cut helicities in the states of~\eqref{eq:states} that have no common pair.
All cut partons are then gluons, so both theories give the same contribution (App.~\ref{app:states}).
The same rule requires a common pair to have one parton of each helicity.
Two scalars count as such a pair, and the kind of parton is unrestricted.
We sum over gluon and quark pairs in QCD and over the full multiplet in the supersymmetric theory.

In Fig.~\ref{fig:states}(c) the color order places $e$ next to both fast partons and $h$ next to gluons~4 and~5.
We multiply the three tree amplitudes~\cite{Parke:1986gb} and divide by the six-gluon tree amplitude.
At a large gap we obtain one factor per cluster times a function $G$ of the pair,
\begin{equation}
\label{eq:trees}
\frac{A_QA_0A_P}{T_6}=\frac{P^+Q^-}{\kappa^2}\,\rho\;G(\xi),\qquad \xi=\frac{\ang fe\,\ang gh}{\ang fg\,\ang eh}\,.
\end{equation}
The product of the cluster factors is proportional to $\rho$ (App.~\ref{app:spinors}).
Exchanging the two partons of the pair changes $\xi$ into $1-\xi$.

Each kind of pair contributes the function in~\eqref{eq:trees} to the sums in~\eqref{eq:splitting}.
It is the splitting function of a gluon into two partons of opposite helicities, with $\xi$ in place of the momentum fraction.
The sum $G_{\rm QCD}$ includes two gluons with either gluon of negative helicity and a quark pair with weight $n_f/N_c$.
Summing over the full multiplet gives $G_{\rm susy}$~\cite{Bern:1994zx}.
We obtain
\begin{equation}
\label{eq:splitting}
G_{\rm QCD}(\xi)=\frac{\xi^4+(1-\xi)^4}{\xi(1-\xi)}+\frac{n_f}{N_c}\bigl[\xi^2+(1-\xi)^2\bigr],\qquad G_{\rm susy}(\xi)=\frac1{\xi(1-\xi)}\,.
\end{equation}
The soft gluon poles agree, so the difference is a polynomial.

We average over the decay at fixed transverse momentum of the pair before integrating over the disk.
An overline now denotes the decay average.
Let $\chi$ and $\psi$ be the polar angle and azimuth of $e$ about the direction of $f$ in the pair rest frame.
At a large gap $\xi=s+\bigl(|K_\T|/\sqrt{K^2}\bigr)\sqrt{s(1-s)}\,e^{i\psi}$ with $s=\sin^2(\chi/2)$.
For $n_f\neq N_c$ the difference of the two sums grows as $|\xi|^2$ at the edge of the disk, so the joint integral over the decay angles and the disk does not converge absolutely.
In four dimensions the beta function term therefore depends on the order of integration.
The limit from $\varepsilon<0$ gives the order used here, with the decay average before the integral over the disk (App.~\ref{app:epsilon}).
Every positive power of the azimuth-dependent term averages to zero.
Since $s$ is uniform between 0 and~1, a polynomial in $\xi$ thus averages to its integral from 0 to~1.
The soft gluon pole $1/\xi$ has azimuthal mean $1/s$ for $s>|K_\T|^2/\kappa^2$ and zero below.
We obtain
\begin{equation}
\label{eq:means}
\begin{aligned} \av{G_{\rm QCD}-G_{\rm susy}}&=\av{-4+2\,\xi(1-\xi)+\tfrac{n_f}{N_c}\bigl[1-2\,\xi(1-\xi)\bigr]}=-b,\\ \av{G_{\rm susy}}&=\av{\tfrac1\xi+\tfrac1{1-\xi}}=-2\log\frac{|K_\T|^2}{\kappa^2}\,. \end{aligned}
\end{equation}
At each transverse momentum the splitting functions without their soft poles integrate to $-b$.
This integral is known from the one-loop beta function~\cite{Caron-Huot:2016cwu}.

The integral over the phase space of the fast partons leaves a weight $1/(\pi\kappa^2)$ on the disk, so the common pair contributes
\begin{equation}
\label{eq:pair}
D_{\rm pair}=\rho\int_{|K_\T|<\kappa}\frac{d^2K_\T}{\pi\kappa^2}\,\Bigl(-2\log\frac{|K_\T|^2}{\kappa^2}-b\Bigr)=(2-b)\,\rho.
\end{equation}
The logarithmic term averages to 2 over the disk and the constant stays unchanged.
Since $\rho/\kappa^2$ is independent of the gap (App.~\ref{app:spinors}), the disk area gives the factor $e^{-Y}$.

The single common gluon gives zero at the first power in four dimensions.
In $4-2\varepsilon$ dimensions its term of order $\varepsilon$ multiplies infrared poles from the loop and further soft or collinear partons.
These products, including those with $b$, cancel after renormalization (App.~\ref{app:epsilon}).
At one loop $b$ gives the coefficient of the running coupling in units of $N_c$ and, up to sign and normalization, the collinear anomalous dimension of the gluon.

We have obtained~\eqref{eq:pair} for the common pair.
Its beta function term accounts for the entire difference between QCD and the maximally supersymmetric theory at the first power.
In the next section we sum the states without a common pair.

\section{The other intermediate states}
\label{sec:other}

We now derive the difference $\rho^*-\rho$ between~\eqref{eq:main} and~\eqref{eq:pair} from states without a common pair.
For two separate pairs $h$ lies only on the cut in $P^2$ and $e$ only on the cut in $Q^2$ (Fig.~\ref{fig:states}(d)).
A common gluon can also occur with a third parton on one cut.
We begin with the one-loop discontinuity through which the change of direction contributes.

For either cluster, the only quantity from the other cluster that enters the one-loop discontinuity is the direction of the color-adjacent parton across the gap.
Let $r$ be the light-like momentum of this parton and $\zeta=r_\T/r^+$ its direction relative to gluon~2.
We write $\zeta_i$ for the direction of gluon~$i$.
To obtain $\Delta_P$ and $\Delta_Q$ we divide the discontinuities of $L_1$ in the squared masses by $2\pi i$ and omit terms independent of the other cluster.
Angles refer to the cluster rest frame, where $\theta_{r3}$ is the angle between the parton and gluon~3.
We find
\begin{equation}
\label{eq:oneloop}
\begin{aligned} \Delta_P(\zeta)&=\log\frac{1+\cos\theta_{r3}}{1+\cos\theta_{r2}}=2\log\Bigl|\frac{\zeta-\zeta_4}{\zeta-P^-/q^*}\Bigr|+\text{const}\;\longrightarrow\;\text{const}+2\Re\frac{\delta_P}{\zeta},\\ \Delta_Q(\zeta)&=\log\frac{1+\cos\theta_{r6}}{1+\cos\theta_{r1}}=2\log\Bigl|\frac{\zeta-\zeta_5}{\zeta-q/Q^+}\Bigr|+\text{const}\;\longrightarrow\;\text{const}+2\Re(\delta_Q^*\,\zeta)\,. \end{aligned}
\end{equation}
In the first line the argument of the logarithm has a pole opposite to gluon~2, along the exchanged momentum, and a zero opposite to gluon~3, along gluon~4.
The pole position minus the zero position is $\delta_P$ in~\eqref{eq:numbers}.
The arrows in both lines of~\eqref{eq:oneloop} indicate the expansion at a large gap.
The parton in the first line belongs to the incoming cluster, where $|\zeta|$ is large.
The expansion in that line therefore starts with $\delta_P/\zeta$ and its complex conjugate.
This weak dependence gives the factor $e^{-Y}$ here, much like the disk area for the common pair.

In Fig.~\ref{fig:states}(d) parton $e$ of direction $\zeta$ replaces gluon~5 next to the outgoing cluster in the color order.
At a large gap the discontinuity of that cluster changes by $\delta_P(1/\zeta-1/\zeta_5)$ plus its complex conjugate.
The product of the two tree amplitudes on the cut in $Q^2$ gives each direction the complex weight $\omega_Q(\zeta)$ of~\eqref{eq:weights}.
The circle $|\zeta|=\zeta_0$ specifies a fixed rapidity inside the gap.
Outside it the parton lies on the incoming side, where the expansion holds.
Integrating over that range gives
\begin{equation}
\label{eq:direction}
\int_{|\zeta|>\zeta_0}\!d^2\zeta\;\omega_Q(\zeta)\,\Bigl(\frac1\zeta-\frac1{\zeta_5}\Bigr)=\delta_Q^*,\qquad \zeta_0=\frac{\kappa Q^-}{Q^2}=\frac{P^2}{P^+\kappa}\,.
\end{equation}
The integrand is a total derivative in $\zeta^*$ (App.~\ref{app:states}), so only the contribution on the circle remains, the coefficient of $\zeta$ in the second line of~\eqref{eq:oneloop}.
The change in the term proportional to $1/\zeta$ thus gives $\delta_P\,\delta_Q^*=\rho^*$.
The direction relative to gluon~1 is $(1/\zeta)^*$.
Equation~\eqref{eq:direction} gives $\delta_Q^*$ a second meaning.
We measure the direction of the gluon next to the gap relative to gluon~1.
We obtain $\delta_Q^*$ by integrating the change in the complex conjugate of that direction over the scattering inside the incoming cluster.
The integral extends over the incoming side of the gap, and the product of the tree amplitudes gives the complex weight.

Soft gluons and recoil give the remaining $-\rho$.
We add the states with a common gluon and a third parton on one cut to the remaining contribution from two separate pairs.
For these pairs we take the full contribution for $e$ inside the circle and the term in $1/\zeta^*$ outside.
The common gluon is soft since all components of its momentum are at most of order $e^{-Y/2}$ in the frame where the middle of the gap has zero rapidity.
The single massless common gluon of Sec.~\ref{sec:pair} has only the two fast partons beside it on the cuts.
In that state the two mass shell conditions of~\eqref{eq:common} fix the modulus of its transverse momentum at $\kappa$.
A third parton leaves only one condition, so the momentum fills the disk.
At its edge the other partons on the three-parton cut have zero total squared mass.
The gluon transfers momentum $K$ from the incoming to the outgoing cluster, leaving $P-K$ for the other partons on the cut in $P^2$ and $Q-K$ on the cut in $Q^2$.
This recoil changes the one-loop discontinuity.
Apart from recoil the terms cancel or give a total derivative (App.~\ref{app:states}).
Its value on the circle gives $-1$ in brackets in the sum over states without a common pair,
\begin{equation}
\label{eq:other}
D_{\rm other}=\rho^*-\rho\,\biggl[\int_{|\zeta|<\zeta_0}\frac{d^2\zeta}{\pi\zeta_0^2}+\int_{|\zeta|>\zeta_0}\frac{\zeta_0^2\,d^2\zeta}{\pi|\zeta|^4}-1\biggr]=\rho^*-\rho.
\end{equation}
The first integral comes from recoil of the outgoing cluster with a third parton on the cut in $P^2$.
The second integral comes from the corresponding recoil of the incoming cluster.
The common gluon of direction $\zeta$ has transverse momentum $|K_\T|=\kappa|\zeta|/\zeta_0$ in the first integral and $\kappa\zeta_0/|\zeta|$ in the second integral.
Each integral thus gives the disk area (Fig.~\ref{fig:states}(b)) divided by $\pi\kappa^2$, or unity.

We now add~\eqref{eq:pair} and~\eqref{eq:other} to obtain
\begin{equation}
\label{eq:sum}
D=D_{\rm pair}+D_{\rm other}=(2-b)\,\rho+\rho^*-\rho=2\Re\rho-b\,\rho,
\end{equation}
which is~\eqref{eq:main} for two gluons per cluster.
The first power is real in the maximally supersymmetric theory, where it equals $2\Re\rho$.
In QCD the beta function term contains $\rho$ itself and makes the double discontinuity complex.
A reflection of the momenta at fixed helicities interchanges $\rho$ and $\rho^*$ and changes only this term.

In larger clusters each set of adjacent gluons ending at the gap scatters in this way.
A pair of sets, one per cluster, contributes~\eqref{eq:sum} with its own numbers.
The number of an outgoing set is a difference of directions in the rest frame of the set.
We take the direction opposite to the gluon that precedes the set in the color order and subtract the direction opposite to the first gluon of the set.
Neighboring sets differ by one gluon, so the direction opposite to it cancels between them.
This leaves the two directions of $\delta_P$ in~\eqref{eq:numbers}.
The same cancellation in the incoming cluster gives~\eqref{eq:main} for any number of gluons (App.~\ref{app:unitarity}).

We have obtained $\rho^*$ from the change of direction for two separate pairs.
Soft gluons and recoil give $-\rho$ from the rest of these pairs and the states with a common gluon.
The sum including the common pair gives~\eqref{eq:main}.
In the next section we compare this result with two published two-loop amplitudes.

\section{Comparison with published two-loop amplitudes}
\label{sec:comparison}

We test both coefficients in~\eqref{eq:main}, which at the first power gives $D=(1-b)\,\rho+\rho^*$.
Replacing gluons~1 and~2 by a colorless particle leaves two gluons per cluster, with two-loop amplitudes available in both theories.
The QCD amplitude for a Higgs boson and four gluons includes the beta function term.
The four-gluon form factor of the stress-tensor multiplet tests the result in the maximally supersymmetric theory, where $b$ vanishes.

We take the clusters of Sec.~\ref{sec:pair} in cyclic color order $3,4,5,6$.
The colorless particle has squared momentum $(P-Q)^2$, negative at a large gap between incoming and outgoing clusters.
Helicities, counted as outgoing, are all positive in QCD, while any two helicities are negative in the maximally supersymmetric theory.
We apply~\eqref{eq:dd} to each amplitude divided by its tree amplitude.
Gluons~4 and~5 and gluons~3 and~6 are color-adjacent across the gap.
Both tree amplitudes have denominator $\ang34\ang45\ang56\ang63$.
We sum over cut partons for each color-adjacent pair of gluons across the gap, gluons~4 and~5 or gluons~3 and~6.
In each theory the ratio of this sum to the tree amplitude is the same at a large gap as in Secs.~\ref{sec:pair} and~\ref{sec:other}, so the results of those sections apply to each pair (App.~\ref{app:states}).
For gluons~4 and~5, gluon~6 replaces gluon~2 and gluon~3 replaces gluon~1.
We choose a frame with $P_\T=Q_\T=0$, which is possible for any momenta of the two clusters.
In this frame a direction is given by $p_\T/p^+$ for the outgoing cluster and by $p_\T/p^-$ for the incoming cluster.
We consider the direction opposite to gluon~6 in the outgoing cluster rest frame and the direction opposite to gluon~3 in the incoming cluster rest frame.
These directions are smaller than those of gluons~4 and~5 by a factor of order $e^{-Y}$.
Thus each cluster number is minus the direction of its gluon next to the gap.
Their product with the outgoing number conjugated gives the first exponential below.
Summing both pairs at the first power gives
\begin{equation}
\label{eq:colorless}
\rho_H=e^{-(y_4-y_5)-i(\phi_4-\phi_5)}+e^{-(y_3-y_6)-i(\phi_3-\phi_6)},\quad D_{\rm QCD}=2\Re\rho_H-b\,\rho_H,\quad D_{\rm susy}=2\Re\rho_H,
\end{equation}
where $y_i$ and $\phi_i$ are the rapidities and azimuths in the frame with $P_\T=Q_\T=0$.

\mbox{De Laurentis} et al.~\cite{DeLaurentis:2026brm} gave the finite remainder of the leading-color two-loop amplitude for a Higgs boson and four positive-helicity gluons in the heavy top quark effective theory.
Without quarks, Eq.~\eqref{eq:colorless} predicts coefficients $1-\frac{11}{3}=-\frac83$ for $\rho_H$ and unity for $\rho_H^*$.
The coefficients at order $n_f/N_c$ are $\frac23$ and zero, respectively, and both vanish at order $(n_f/N_c)^2$.
We find these coefficients at large gaps by continuing the published amplitude to the four sides of the cuts (App.~\ref{app:method}).

\begin{figure}[t]
\centering
\includegraphics[width=\textwidth]{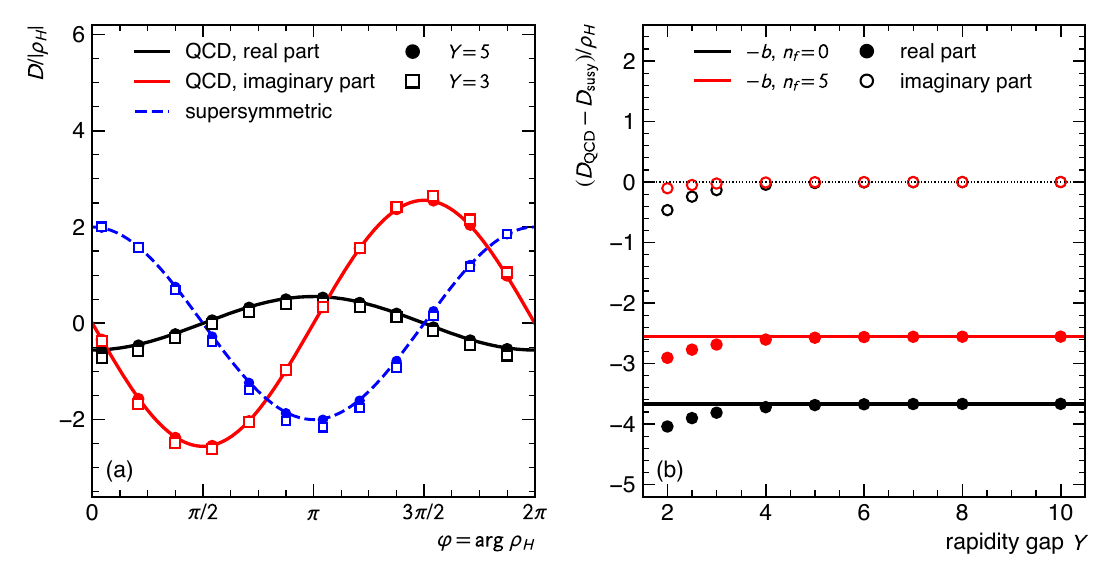}
\caption{%
We compare the two-loop Higgs boson amplitude in leading-color QCD~\cite{DeLaurentis:2026brm} at $N_c=3$ and the two-loop stress-tensor multiplet form factor in the maximally supersymmetric theory~\cite{Guo:2024bsd}, each with four gluons.
Panel (a) gives $D/|\rho_H|$ against $\varphi=\arg\rho_H$.
The curves give~\eqref{eq:colorless} in QCD with $n_f=5$ (real part black, imaginary part red) and in the maximally supersymmetric theory (real, dashed blue).
Filled circles and open squares show the values we computed from the published amplitudes at $Y=5$ and $Y=3$, respectively.
Panel (b) gives the QCD result minus the maximally supersymmetric result, divided by $\rho_H$, against the gap $Y$ at $\varphi=\setPhase$.
Black and red lines give $-b$ for $n_f=0$ and $n_f=5$, respectively.
Filled circles denote real parts, open circles imaginary parts and the dotted line zero.
The gap is the smallest rapidity distance between gluons of the incoming and outgoing clusters.
We take $Q^2/P^2=\setMassRatio$, $p_3^+/P^+=\setXthree$ and $p_6^-/Q^-=\setZsix$.
We evaluated the published iterated integrals at a working precision of about 32 decimal digits (App.~\ref{app:method}).
}
\label{fig:comparison}
\end{figure}

Guo, Wang, Yang and Yin~\cite{Guo:2024bsd} computed the two-loop four-gluon form factor with two negative helicities.
We find that both coefficients are unity, so the double discontinuity is real at large gaps (Fig.~\ref{fig:comparison}(a), blue).
The QCD result minus the supersymmetric result, divided by $\rho_H$, tends to $-b$ with a deviation that falls as $e^{-Y}$ (Fig.~\ref{fig:comparison}(b)).

These comparisons test the second terms of~\eqref{eq:numbers}, the directions of the gluons next to the gap in two-gluon clusters.
Amplitudes with at least six gluons test the first terms, with the total cluster momenta.
We take two negative helicities in the maximally supersymmetric theory.
We find that the double discontinuity agrees with $2\Re\rho$ at large gaps for six gluons~\cite{Gaiotto:2011dt} and, by integrating the published two-loop differential~\cite{Golden:2013lha}, for seven and eight gluons.
The symbol for six to ten gluons~\cite{Caron-Huot:2011zgw}, with its ordered lists of logarithm arguments, gives the full variation of the double discontinuity with the momenta.
In this theory the double discontinuity at large gaps is real and unchanged by reflection of the momenta, so its variation contains none of the terms with a factor $i\pi$ that a symbol omits (App.~\ref{app:method}).
At these gaps this variation agrees with that of $2\Re\rho$.
In QCD the published six-gluon symbol~\cite{Carrolo:2025agz,Carrolo:2026qpu} covers only the terms of maximal weight, with four successive integrations.
At maximal weight the symbol of the QCD double discontinuity agrees with the symbol of the supersymmetric double discontinuity~\eqref{eq:six} at any gap and hence at the first power.
The term with $b$ is absent because it comes from functions of lower weight.
The dependence of this term on total momenta and its form for clusters of three or more gluons rest on the derivation.
A numerical sum over the states in which all gluons of both clusters scatter agrees with the predicted contribution of these states to this term for clusters of two to four gluons (App.~\ref{app:method}).

We have found the predicted double discontinuities in both published two-loop amplitudes at large gaps.
The difference at the first power is the term with $b$ from the common pair.
In the Discussion we explain the physical origin of the correlation and its implications for QCD amplitudes with six or more gluons.

\section{Discussion}
\label{sec:conclusions}

At high energy the scatterings inside two clusters of gluons can be independent even though the clusters exchange momentum across a large rapidity gap.
This picture holds at leading power for the planar two-loop QCD amplitudes studied here.
The double discontinuity of the logarithm of the amplitude isolates the correlation between the scatterings.
We find that the first term in this correlation falls exponentially with the gap and depends on one complex number per cluster (Eq.~\eqref{eq:main}).
A pair of soft partons can take part in both scatterings.
Only the contribution of this common pair depends on the theory, through the first coefficient of the beta function divided by the number of colors.
At this power the real part of the correlation has opposite signs in maximally supersymmetric Yang-Mills theory and in QCD with three colors and up to seven massless flavors.

The one-loop discontinuity of the outgoing cluster depends on the incoming cluster only through the direction of the color-adjacent parton across the gap.
The gluons of the incoming cluster form a narrow beam in the rest frame of the outgoing cluster, so their scattering changes this direction by only a small angle.
We represent directions by points in the transverse plane.
The complex number of the outgoing cluster is the vector from the direction of its gluon next to the gap in the color order to that of the exchanged momentum in the cluster rest frame.
The discontinuity varies with the direction of the color-adjacent parton like the electrostatic potential of two opposite unit charges at the ends of this vector.
In two dimensions each charge gives a logarithm of the distance.
The points for the beam lie far from both charges, at distances that grow exponentially with the gap in units of the separation of the charges.
There the logarithms nearly cancel, leaving a term that depends on the charges only through the vector joining them.
This term falls inversely with distance and hence exponentially with the gap.
The same argument applies with the clusters interchanged, so one vector suffices for each cluster, however many gluons it contains.

A pair of soft partons with rapidity inside the gap can be produced in one scattering and absorbed in the other.
Its contribution involves the same two vectors and gives the entire real part of the first term in the correlation, since the real parts of the other contributions cancel one another.
The kinds of partons matter only for this common pair.
Each possible pair enters with the factor for a gluon to split into it.
Both theories share the part of this factor that becomes singular when one gluon of the pair is much softer than its partner.
The remaining sum over splittings also occurs in the beta function at one loop.
Its first coefficient therefore appears even though the correlation is independent of the renormalization scale.
The gluon, fermion and scalar contributions to this coefficient cancel in the maximally supersymmetric theory.
In QCD the beta function term for these flavors more than cancels what the shared part of the splitting factor contributes to the real part.

These amplitudes are best known in the maximally supersymmetric theory, where analytic results extend to any number of gluons.
The analytic results in QCD cover only part of each such six-gluon amplitude, the terms with the largest number of nested integrations.
At the first power these terms alone give the supersymmetric value of the correlation, which is real.
At this power the dependence on the kinds of partons into which a gluon can split enters through the beta function term, which involves fewer nested integrations.
Yet this term falls at the same rate with the gap and is the larger of the two terms for these flavors.
It reverses the sign of the real part and gives the entire imaginary part.

The scatterings cease to be independent at the first power.
We can, however, regroup the terms at this power into two products, each with one factor per cluster.
We can still specify either factor without knowing even the number of gluons in the other cluster.
The first term in the correlation is unchanged when we replace either cluster by two gluons with the same total momentum, one of them parallel to the gluon next to the gap in the color order.
Two gluons lie outside the clusters, so our result for six gluons fixes this term for every larger number of gluons.
Both clusters consist entirely of gluons, yet the first correction to the picture of independent scatterings depends on the kinds of partons in QCD\@.

\acknowledgments
We thank Sergey Bondarenko for fruitful discussions.
This research is supported in part by the Council for Higher Education of Israel through the grant ``Support Program of the High Energy Physics''.

\paragraph{Data availability.}
The programs and numerical data that support the findings of this article are openly available in the ancillary files of its arXiv version.

\paragraph{Use of AI tools.}
During the preparation of this work, the authors used \mbox{GPT-6.3} Astra, \mbox{GPT-6.2} Sol and Claude Opus 5.6 to write symbolic, numerical, and plotting code, to carry out and check parts of the derivations, and to draft and edit the text. After using these tools, the authors reviewed and verified the code, the derivations, the outputs and the text, and take full responsibility for the content of the publication.

\appendix

\section{Momenta and spinors}
\label{app:spinors}

We give our spinor conventions for the tree amplitudes in the frame of~\eqref{eq:momenta}, the cluster factors in~\eqref{eq:trees} and the spinor form of $\rho$ used in App.~\ref{app:six}.
The spinors refer to the physical momenta, and the signs of incoming momenta cancel in the ratios.
Our spinors and products are
\begin{equation}
\label{eq:spinors}
\begin{gathered} \lambda_i=\sqrt{p_i^+}\,\Bigl(1,\frac{p_{i\T}}{p_i^+}\Bigr),\quad\lambda_1=\sqrt{p_1^-}\,(0,1),\\ \ang ij=\lambda_i^1\lambda_j^2-\lambda_i^2\lambda_j^1,\qquad[i\,j]=\ang ji^*,\qquad \langle i|PQ|j\rangle=\sum_{l\in P}\sum_{l'\in Q}\ang il[l\,l']\ang{l'}j. \end{gathered}
\end{equation}
The direction of gluon $i$ relative to gluon~2 is $\zeta_i=p_{i\T}/p_i^+$, so $\ang ij=\sqrt{p_i^+p_j^+}\,(\zeta_j-\zeta_i)$ for gluons other than gluon~1.

Consider two gluons in each cluster, with $f=P-K$ and $g=Q-K$ on the cuts.
The transverse momenta of the clusters relative to gluons~3 and~6 are $q_3$ and $q_6$, respectively.
At large gaps the outgoing and incoming factors in the tree amplitudes are $c_P$ and $c_Q^*$ up to a phase that cancels in~\eqref{eq:trees}.
The spinor products give
\begin{equation}
\label{eq:coefficients}
\begin{aligned} c_P&=\frac{\ang23}{\ang2f\,\ang f3}\to\frac1q-\frac1{q_3},\qquad q_3=q-\frac{P^+}{p_3^+}\,p_{3\T},\qquad \frac{P^2c_P}{P^+}=\delta_P^*,\\ c_Q&=\frac1q-\frac1{q_6},\qquad q_6=q-\frac{Q^-}{p_6^-}\,p_{6\T},\qquad \frac{Q^2c_Q}{Q^-}=\delta_Q^*,\qquad \rho=\kappa^2c_Pc_Q^*. \end{aligned}
\end{equation}
The spinor ratio for $c_P$ tends to $1/q-1/q_3$ at a large gap, and the last equalities hold exactly for $c_P=1/q-1/q_3$ and $c_Q=1/q-1/q_6$.
These factors give the cluster dependence in~\eqref{eq:trees} after division by $T_6$, and $\rho/\kappa^2=c_Pc_Q^*$ is independent of the gap.

In App.~\ref{app:six} we consider two gluons per cluster at any gap and use $\rho$ for the spinor expression
\begin{equation}
\label{eq:rho}
\rho=\frac{P^2Q^2\,\ang23\ang16}{\langle2|PQ|6\rangle\,\langle1|QP|3\rangle}\ \longrightarrow\ \delta_P^*\,\delta_Q\quad\text{(large gap)}\,.
\end{equation}

\section{Six gluons at any gap in the maximally supersymmetric theory}
\label{app:six}

To take the large-gap limit we write the known six-gluon double discontinuity in terms of the spinor form~\eqref{eq:rho} of $\rho$ and three cross ratios.
Let $s_{ij}$ and $s_{ijk}$ denote the squared sums of the indicated momenta counted as outgoing.
We use the relations
\begin{equation}
\label{eq:crossratios}
\begin{gathered} U=\frac{s_{12}s_{45}}{s_{123}s_{345}},\qquad \frac{v}{v-1}=\frac{s_{34}s_{61}}{s_{345}s_{234}},\qquad \frac{w}{w-1}=\frac{s_{56}s_{23}}{s_{123}s_{234}},\\ |\rho|^2=vw,\qquad|1-\rho|^2=U(1-v)(1-w)\,. \end{gathered}
\end{equation}
The usual cross ratios are $U$, $v/(v-1)$ and $w/(w-1)$.
We take $P^2$ and $Q^2$ to be the only positive planar invariants, which holds at every sufficiently large gap.
In this region all four invariants in $U$ are negative, $v$ and $w$ lie between 0 and~1, and~\eqref{eq:six} holds.
For larger clusters $U$ also involves four negative invariants, those of $P-Q$ and of gluons~$k$ and $k+1$ in the numerator and those of $P$ with gluon~$k+1$ and of $Q$ with gluon~$k$ in the denominator.
The leading-power form conjectured for negative invariants and two gluons at each end~\cite{DelDuca:2008jg} is a product of one function per cluster and a Regge factor, which drops out of $D$.

The proposed exponentiation~\cite{Bern:2005iz} gives the two-loop logarithm in terms of the one-loop amplitude and a constant.
The difference from this expression for six or more gluons is the two-loop remainder function~\cite{Goncharov:2010jf}.
The one-loop term has no double difference.
Since the usual expansion parameter for the remainder function is $N_c\alpha_s/(2\pi)=2a$, we take four times~\eqref{eq:dd} with this function in place of $L_2$.
In the variables of~\eqref{eq:crossratios} we obtain
\begin{equation}
\label{eq:six}
D_{\rm susy}=4\Re\mathrm{Li}_2(\rho)-\mathrm{Li}_2(v)-\mathrm{Li}_2(w)+\mathrm{Li}_2\Bigl(1-\frac1U\Bigr)-2\,[\arg(1-\rho)]^2.
\end{equation}
Gaiotto, Maldacena, Sever and Vieira gave the double discontinuity in 2011 (App.~B.1 of Ref.~\cite{Gaiotto:2011dt}).
The right side of~\eqref{eq:six} equals half their function $X_3$ after its continuation from positive cross ratios to the region where $P^2$ and $Q^2$ are the only positive planar invariants.
The symbol of~\eqref{eq:six} is four times Eq.~(39) of Dixon, Drummond and Henn~\cite{Dixon:2011pw}.

At large gaps $v\to(P^2/Q^2)(Q^-/P^+)|\delta_Q|^2$ and $w\to(Q^2/P^2)(P^+/Q^-)|\delta_P|^2$.
Both variables are of order $e^{-Y}$, and~\eqref{eq:six} reduces to $2\Re\rho$ at the first power.
The first power approximates the result for two gluons per cluster when $\kappa$ is small compared with $|q|$, $|q_3|$, $|q_6|$, $P^2/|q|$ and $Q^2/|q|$.

\section{States without a common pair}
\label{app:states}

We derive~\eqref{eq:other} for two gluons per cluster by integrating over directions in the plane $\zeta=r_\T/r^+$.
We use the circle $|\zeta|=\zeta_0$ of~\eqref{eq:direction}.
Consider a parton between gluons~4 and~5 in the color order.
The products of tree amplitudes on the cut in $P^2$ and on the cut in $Q^2$ give the respective weights $\omega_P$ and $\omega_Q$ in this plane,
\begin{equation}
\label{eq:weights}
\omega_P=\frac1\pi\Bigl[\frac1{\zeta-\zeta_4}-\frac1{\zeta-\zeta_5}\Bigr]\partial_{\zeta^*}\Delta_P,\qquad \omega_Q=-\frac1\pi\Bigl[\frac1{\zeta-\zeta_4}-\frac1{\zeta-\zeta_5}\Bigr]\partial_{\zeta^*}\Delta_Q.
\end{equation}
The poles at $\zeta_4$ and $\zeta_5$ give the soft gluon factor of the color-adjacent gluons.
The derivatives and the relative sign follow from the one-loop discontinuities.
The integrals of $\omega_P$ and $\omega_Q$ over the plane give $\Delta_P(\zeta_5)$ and $\Delta_Q(\zeta_4)$, respectively, up to infrared poles independent of the other cluster.
The pole on the cut in $P^2$ comes from a parton parallel to gluon~4 and that on the cut in $Q^2$ from a parton parallel to gluon~5.
Both negative-helicity gluons are on the same side of each cut, so the one-loop discontinuities agree in the two theories~\cite{Bern:1994zx}.

The helicity rule of Sec.~\ref{sec:pair} fixes the partons in the absence of a common pair.
At least one of the two cluster amplitudes has only two partons on its cut.
Since the external gluons have positive helicity, both partons have negative helicity there and positive helicity across the cut.
The two other partons must then have negative helicity in the other cluster amplitude.
A matter pair (a quark pair, a pair of adjoint fermions or a scalar pair) counts as one parton of each helicity, so all the partons on the cuts are gluons.
For a common pair each cluster amplitude needs at least two partons of negative helicity among the three partons on its cut.
Since a common parton has opposite helicities in the two cluster amplitudes, the pair has one parton of each helicity and its kind is unrestricted.
Both fast partons then have negative helicity in the cluster amplitudes and positive helicity in $A_0$.
No tree amplitude on the cuts contains more than one matter pair, so no Yukawa coupling enters.
The argument uses the helicity rule only for $A_P$ and $A_Q$, so it also applies to the QCD amplitude of Sec.~\ref{sec:comparison} with four gluons of positive helicity.

The helicity argument does not apply to the amplitude with a colorless particle in the maximally supersymmetric theory (Sec.~\ref{sec:comparison}), since two of the four gluons have negative helicity.
Since supersymmetry makes the sum over the multiplet on the cuts proportional to the supersymmetric tree amplitude, their ratio is independent of which two gluons have negative helicity.
In both theories we take the ratio of the sum over states on the cuts to the tree amplitude.
The QCD tree amplitudes for the colorless particle and positive-helicity gluons have the same numerator, which cancels between $A_0$ and the tree amplitude in the denominator.
In both theories the remaining numerator is the same function of the momenta on the cuts as in Secs.~\ref{sec:pair} and~\ref{sec:other}.
At a large gap the denominators are those of these sections with the replacements for gluons~1 and~2 given in Sec.~\ref{sec:comparison}.
A state with two separate pairs contributes to the sums for both color-adjacent pairs of gluons across the gap.
The two contributions add at the first power after the subtraction in~\eqref{eq:states}.
The results of Secs.~\ref{sec:pair} and~\ref{sec:other} therefore hold at a large gap for both amplitudes with a colorless particle.

We denote the contribution of the two separate pairs by $D_1$ after subtracting the product of the single discontinuities.
A common gluon $K$ with a third parton on the cut in $P^2$ gives $D_2$.
Exchanging the clusters puts the third parton on the cut in $Q^2$ and gives $D_3$.
In $\Delta_P(\infty)$ and $\Delta_Q(0)$ the momentum $r$ is parallel to gluon~1 and gluon~2, respectively.
At large gaps we obtain
\begin{equation}
\label{eq:groups}
\begin{aligned} D_1&=\int d^2\zeta\,\omega_Q\,\bigl[\Delta_P(\zeta)-\Delta_P(\zeta_5)\bigr],\\ D_2&=-\int_{|\zeta|<\zeta_0}\!d^2\zeta\,\omega_Q\,\Bigl[\Delta_P(\zeta)-\Delta_P(\infty)-2\Re\frac{\delta_P^*\,\zeta}{\zeta_0^2}\Bigr],\\ D_3&=-\int_{|\zeta|>\zeta_0}\!d^2\zeta\,\omega_P\,\Bigl[\Delta_Q(\zeta)-\Delta_Q(0)-2\Re\frac{\delta_Q\,\zeta_0^2}{\zeta}\Bigr]\,. \end{aligned}
\end{equation}
In $D_2$ the third parton lies between $f$ and $K$ in $A_P$ and between $f$ and $g$ in $A_0$.
Integration over its direction therefore gives the discontinuity of the cluster of momentum $P-K$ along $g$ minus that along $K$.
The last term in the bracket in $D_2$ accounts for the change in $\Delta_P$ along $g$ due to the recoil $-K_\T$.

We choose $\Delta_P(\infty)=0$ and $\Delta_Q(0)=0$.
Then $\Delta_P=2\Re(\delta_P/\zeta)$ outside the circle and $\Delta_Q=2\Re(\delta_Q^*\zeta)$ inside it.
Outside the circle we neglect $\zeta_4$ in the bracket of~\eqref{eq:weights}, which becomes $H=1/\zeta-1/(\zeta-\zeta_5)$.
Inside the circle the terms in $\Delta_P(\zeta)$ cancel between $D_1$ and $D_2$.
The subtraction in $D_1$ proportional to $\Delta_P(\zeta_5)$ is of order $e^{-2Y}$ there.
The recoil term in $D_2$ gives $-\rho$ upon using $\omega_Q=-\delta_Q/[\pi(\zeta-\zeta_4)]$.
This is the contribution of the first integral in~\eqref{eq:other}.

Outside the circle we integrate by parts.
Since $H(1/\zeta-1/\zeta_5)=1/\zeta^2$, the term proportional to $\delta_P$ has integrand $-(\delta_P/\pi)\,\partial_{\zeta^*}(\Delta_Q/\zeta^2)$.
The boundary term is $1/(2\pi i)$ times the counterclockwise integral of $\delta_P\Delta_Q/\zeta^2$ around the circle and gives $\rho^*$.
The same integration without the factor $\delta_P$ gives~\eqref{eq:direction}.
The terms in $\delta_P^*$ from $D_1$ and the part of $D_3$ without recoil add to $-(\delta_P^*/\pi)\,H\,\partial_{\zeta^*}[{(1/\zeta^*-1/\zeta_5^*)\Delta_Q}]$.
The pole of $H$ at $\zeta_5$ gives zero because the square bracket vanishes there.
The circle contributes $\rho$, corresponding to the term $-1$ in~\eqref{eq:other}.
At the first power the part of the recoil term of $D_3$ proportional to $\delta_Q^*$ averages to zero over the phase of $\zeta$.
The mean integrand for this recoil at that power is therefore $-(\delta_P^*\delta_Q/\pi)\,\zeta_0^2/|\zeta|^4$.
This gives $-\rho$, the contribution of the second integral in~\eqref{eq:other}.
Adding the recoil and circle contributions gives
\begin{equation}
\label{eq:groupsum}
D_1+D_2+D_3=\rho^*-\rho.
\end{equation}

Each group of states separately gives a logarithm.
At fixed large gap we find $D_1={\rho^*-\rho}+\rho\log|\rho|^2$, $D_2=-\rho\log w$ and $D_3=-\rho\log v$ for two gluons in each cluster.
Since $|\rho|^2=vw$ by~\eqref{eq:crossratios}, the terms of order $Ye^{-Y}$ cancel in the sum.

\section{The common gluon in \texorpdfstring{$4-2\varepsilon$}{4-2 epsilon} dimensions}
\label{app:epsilon}

We show that the poles multiplying the contribution of a single common gluon cancel, so that the four-dimensional states of Secs.~\ref{sec:pair} and~\ref{sec:other} give all of $D$ at the first power.
The gluon has transverse momentum in $2-2\varepsilon$ dimensions.
Its momentum $m$ in the extra dimensions gives it a mass in four dimensions, with $|K_\T|^2+m^2=\kappa^2$.
The mean over directions of the full transverse momentum is $\av{m^2}=-\varepsilon\kappa^2/(1-\varepsilon)$.
By~\eqref{eq:currents} a common gluon of mass $m$ contributes $m^2\rho/\kappa^2$ at one loop in both theories.
The angular mean gives
\begin{equation}
\label{eq:epsilon}
\frac{L_1(+,+)-L_1(+,-)-L_1(-,+)+L_1(-,-)}{(2\pi i)^2}=\frac{\av{m^2}}{\kappa^2}\,\rho=-\varepsilon\,\rho+O(\varepsilon^2)\,.
\end{equation}
Thus $L_1$ has zero double difference in four dimensions.
The first equality in~\eqref{eq:epsilon} omits a factor from the coupling and phase space normalizations that tends to unity for $\varepsilon\to0$.
In $4-2\varepsilon$ dimensions a change of renormalization scale at fixed bare coupling multiplies $L_2$ by a factor tending to unity for $\varepsilon\to0$ and, like a finite change of coupling scheme, adds a momentum-independent constant and $L_1$ with a finite coefficient.
The constant drops out of the double difference, which stays finite for $L_2$ and is of order $\varepsilon$ for $L_1$, so $D$ is unchanged in this limit.

A quark pair of momentum $K$ in $4-2\varepsilon$ dimensions gives an example of a finite contribution from~\eqref{eq:epsilon}.
We define $x$ by $K^2=\kappa^2(1-x)$, so that $\kappa^2x$ is the squared transverse momentum in all $2-2\varepsilon$ dimensions.
For the quark pair we omit another such normalization factor.
The quark pair contributes
\begin{equation}
\label{eq:quarkpair}
D_{q\bar q}=\rho\,\frac{n_f}{N_c}\,\frac{2-2\varepsilon}{3-2\varepsilon}\int_0^1\!dx\,x^{-\varepsilon}(1-x)^{-1-\varepsilon}\Bigl[(1-x)-\frac{\varepsilon\,x}{1-\varepsilon}\Bigr]\ \longrightarrow\ \frac23\,\frac{n_f}{N_c}\,\rho\,(1+1)\quad(\varepsilon\to0)\,.
\end{equation}
The first contribution in parentheses is the term proportional to $n_f$ in~\eqref{eq:pair}.
The second contribution enters the sum of poles in~\eqref{eq:poles}, which vanishes.
It comes from $K^2\to0$, where the collinear pole multiplies $-\varepsilon\rho$ in~\eqref{eq:epsilon}.

We use the one-loop poles for the renormalized coupling~\cite{Liu:2026mcj,Aybat:2006wq}, extending the sum over pairs to our incoming gluons.
Each color-adjacent pair contributes $-I_{ij}$ and each gluon $-b/(2\varepsilon)$.
All lines here are gluons.
At renormalization scale $\mu$ we have $I_{ij}=\varepsilon^{-2}+\varepsilon^{-1}\log(\mu^2/|2p_i\cdot p_j|)$, where the absolute value results from averaging over the two sides of each cut.
The amplitudes $A_Q$, $A_0$ and $A_P$ together have six more partons than the external amplitude since $f$, $K$ and $g$ each occur twice.

A soft gluon on a cut can run beside any of the lines $f$, $K$ and $g$, on either side in the color order.
Let $l$ denote this line, which joins two amplitudes.
The color-adjacent parton on the chosen side of $l$ is $i$ in one amplitude and $j$ in the other.
Integrating the product of the two soft factors over the soft gluon gives the poles $I_{il}+I_{lj}-I_{ij}$.
The color-adjacent partons on the outer sides are gluons~2 and~3 for $f$, gluons~4 and~5 for $K$ and gluons~6 and~1 for $g$.
These sides give the three brackets in~\eqref{eq:polesum}.
The partons $i$ and $j$ on the inner side of each line are the other two lines.
The three inner sides thus give the last three terms of~\eqref{eq:polesum}, and the sum over all six sides is $\mathcal I$.

A collinear pair can replace any of the three lines.
We have already counted the soft poles of the splitting functions in the soft gluon contribution.
Without these poles the splitting functions average to $-b$ by~\eqref{eq:means}.
The integral over the squared mass of the pair near zero gives $-1/\varepsilon$, so the collinear pair contributes $+b/\varepsilon$ for each line.
The poles multiplying~\eqref{eq:epsilon} therefore sum to
\begin{equation}
\label{eq:poles}
\underbrace{-\,\mathcal I-\frac{3b}{\varepsilon}}_{\text{loops, less the poles of }L_1}\;\;\;\underbrace{+\,\mathcal I+\frac{3b}{\varepsilon}}_{\text{soft and collinear partons}}=0,
\end{equation}
where $\mathcal I$ is the sum over color-adjacent pairs in the three amplitudes less the sum in the external amplitude,
\begin{equation}
\label{eq:polesum}
\mathcal I=(I_{2f}+I_{f3}-I_{23})+(I_{4K}+I_{K5}-I_{45})+(I_{6g}+I_{g1}-I_{61})+I_{fK}+I_{Kg}+I_{gf}\,.
\end{equation}
The cancellation holds at each common gluon momentum $K$, both for the terms with $b$ and for those without it.

For two-gluon clusters the integral for the common pair converges absolutely for $\varepsilon<0$, so we may integrate over the decay angles first.
Absolute convergence then fails only for two separate pairs (Fig.~\ref{fig:states}(d)), where the six-parton amplitude $A_0$ has simple poles at $(P-e)^2=0$ and $(Q-h)^2=0$ inside the integration region.
The $i0$ prescriptions change sign across the cuts in $P^2$ and $Q^2$, respectively, so the mean over the two sides of each cut gives the principal value of each pole.
At each pole $A_0$ factorizes into two four-parton tree amplitudes joined by one parton.
Including $A_P$ and $A_Q$ gives four tree amplitudes.
In four dimensions each needs two partons of negative helicity, for a total of eight such partons.
The joining parton and the four partons on the cuts have negative helicity at only one end of each line.
These five partons and gluons~1 and~2 give only seven negative helicities.
The residue of the product $A_QA_0A_P$ therefore vanishes in four dimensions.
The count also holds for matter pairs, with one parton of each helicity per pair, and for gluons polarized in the extra dimensions, which count as scalars.
Invariance under rotations in the extra dimensions requires the residue summed over polarizations to start at second order in the extra-dimensional components of $e$ and $h$, so its angular mean is of order $\varepsilon$.
The leading soft term near $h=e$, where both denominators vanish, is odd in $h-e$ and averages to zero over directions.
The propagator between $h$ and $e$ is singular whenever they are parallel, even at different energies.
The integral over their common direction grows only as the inverse of the angle between them, and this growth is integrable.
Subtracting the product of the two single discontinuities in~\eqref{eq:states} removes the leading term in the forward regions where $h$ approaches gluon~4 or $e$ approaches gluon~5.
Thus no pole in $\varepsilon$ compensates the factor of order $\varepsilon$, and neither pole of $A_0$ contributes in the limit.

For larger clusters we take generic momenta at a large gap.
A propagator with at least three partons on each side can give a pole when its squared momentum vanishes.
Such poles also occur in $A_P$ and $A_Q$ on three-parton cuts, even for the common pair, and in $A_0$ when only some gluons of a cluster scatter (App.~\ref{app:unitarity}).
The principal value prescription and the count of negative helicities are the same as for two-gluon clusters, and the angular mean of each residue is again of order $\varepsilon$.
The arguments for $h$ near $e$ and for parallel $h$ and $e$ also apply.

A finite contribution requires a pole in $\varepsilon$ at a pole of a tree amplitude.
The squared momentum in the propagator stays nonzero when a parton on the cut becomes soft.
The common gluon and its color-adjacent parton on a three-parton cut lie on the same side of the propagator at the pole when both are parallel to the external gluon next to the gap.
Otherwise two parallel partons on one cut lie on opposite sides, or one of them is absent from the amplitude with the pole.
At most one tree amplitude can then grow as the inverse of the angle between the partons.
This singularity is integrable.
In the exceptional case the three pairwise angles between the common gluon, its color-adjacent parton and the external gluon next to the gap shrink together and only the amplitude with the pole grows, as the inverse square of their common scale.
The integral over the directions of both partons still converges by power counting.
In the forward region a parton on a cut approaches an external gluon of its cluster in direction and energy.
The leading term on a three-parton cut is odd in the difference of the two momenta and averages to zero over directions.
A two-parton cut has a forward region only when exactly two gluons of a cluster scatter, and the subtraction in~\eqref{eq:states} removes the leading term there.
The remaining forward terms are integrable.
The integrals for all other configurations of parallel momenta converge by power counting.
The poles of the tree amplitudes therefore contribute at order $\varepsilon$ for larger clusters too.

The limit of the integral over intermediate states for $\varepsilon\to0$ is the four-dimensional integral with the decay angles integrated first, plus the products of poles with~\eqref{eq:epsilon}.
Since these products cancel after renormalization, the four-dimensional integral gives the full limit and the common pair alone contributes the term with $b$.
The published amplitude for a Higgs boson and four gluons was computed in dimensional regularization, so its double discontinuity contains every finite term that this limit could miss.
In Sec.~\ref{sec:comparison} we find that at large gaps this double discontinuity agrees with the four-dimensional sum over all states at each power of $n_f/N_c$.

\section{Unitarity, and clusters of three or more gluons}
\label{app:unitarity}

We derive the unitarity relation behind~\eqref{eq:states} and use it for clusters of three or more gluons.
The propagators of the intermediate states of the outgoing cluster contain $+i0$.
The propagators with opposite prescriptions differ by a delta function on the mass shell.
Reversing the sign for all these states removes from $M_n(+,\cdot)$ the scattering inside the outgoing cluster on the mass shell.
The cuts are compatible because the clusters share no gluons and at large gaps only energies inside a cluster give positive color-adjacent invariants.
For example, $(p_2-P)^2=P^-Q^+-|q|^2$ is negative since $P^-Q^+$ is of order $e^{-Y}$.
The planar S matrices $S_P$ and $S_Q$ of the cluster gluons thus give
\begin{equation}
\label{eq:unitarity}
\begin{aligned} M_n(+,\cdot)=S_P\,M_n(-,\cdot),\qquad M_n(\cdot,+)&=M_n(\cdot,-)\,S_Q,\\ M_n(+,+)-M_n(+,-)-M_n(-,+)+M_n(-,-)&=(S_P-1)\,M_n(-,-)\,(S_Q-1)\,. \end{aligned}
\end{equation}
These relations hold order by order in $a$ in $4-2\varepsilon$ dimensions.
At lowest order $S_P-1$ is an integral over the partons on the cut with a tree amplitude.
Each of the two $S$ matrices contributes a factor $i$, and the product of three tree amplitudes has a coupling factor $(4\pi N_c\alpha_s)^2=(16\pi^2a)^2$ beyond that of $T_n$.
Combining these factors with the four-parton phase space and dividing by $(2\pi i)^2$ in~\eqref{eq:dd} gives the normalization $4/\pi^2$ in~\eqref{eq:states}.

The logarithm removes the product of the single discontinuities.
Consider, for example, the planar eight-gluon amplitude of the maximally supersymmetric theory in multi-Regge kinematics.
At leading logarithmic accuracy this product gives the double discontinuity of the amplitude itself for two pairs of produced gluons with no gluon in common~\cite{Bartels:2020twc}.
A common parton passes from one cut to the other without interaction.
Neither cut contains all the partons on the other cut since $P-Q=p_2-p_1$ is space-like.
At two loops the states with three tree amplitudes have four partons in all and at least two partons on each cut.
Thus the only possibilities are the common pair of Sec.~\ref{sec:pair} and the states of Sec.~\ref{sec:other} with two separate pairs or a common gluon with a third parton on one cut.
The single common gluon of Sec.~\ref{sec:pair} is the only three-parton state with a loop that we need to consider at the first power.

One set of color-adjacent gluons scatters in each cluster at order $a^2$ in the logarithm.
Take $A=\{i,\dots,k\}$ in the outgoing cluster and $B=\{k+1,\dots,j\}$ in the incoming cluster, each with at least two gluons.
The letters also denote the total set momenta, and gluon~$n+1$ is gluon~1.
For generic momenta this pair of sets contributes~\eqref{eq:sum} with the numbers $\delta_A$ and $\delta_B$ of~\eqref{eq:sets} in place of $\delta_P$ and $\delta_Q$.
The sum over sets extends by continuity to all other momenta because any infinite direction cancels between neighboring sets.
Gluons~$i-1$ and $j+1$ replace gluons~2 and~1, while gluons~$i$ and $j$ replace gluons~3 and~6.
Since each tree amplitude on the cuts has two partons of negative helicity, spinor products inside a set cancel against $T_n$.
The factor $c_A=\ang{i{-}1}{i}/(\ang{i{-}1}{f}\,\ang fi)$ replaces $c_P$ in~\eqref{eq:coefficients}.
At a large gap we have $A^2c_A/A^+=\delta_A^*$.
The same argument applies to the incoming set.
In either cluster a set omitting the gluon next to the gap depends only on its own gluons and its two color-adjacent gluons.
Since none belongs to the other cluster, the set drops out of the double difference of the logarithm.
Summing over sets ending at the gap gives
\begin{equation}
\label{eq:sets}
\begin{gathered} D=\sum_{A,B}\bigl(2\Re\rho_{AB}-b\,\rho_{AB}\bigr),\qquad \rho_{AB}=\delta_A^*\delta_B,\\ \delta_A=X_{i-1}(A)-X_i(A),\qquad X_s(A)=\frac{A^--A_\T\,\zeta_s^*}{A_\T^*-A^+\zeta_s^*}\,. \end{gathered}
\end{equation}
Here $X_s(A)$ is the direction opposite to gluon~$s$ in the set rest frame, measured relative to gluon~2.
For the incoming set $\delta_B=X_{j+1}(B)-X_j(B)$ uses directions relative to gluon~1.
These numbers reduce to those of~\eqref{eq:numbers} for whole clusters of two gluons.

The momentum of gluon $i$ lies in a plane with the total momenta of the set and of the set without this gluon.
The direction opposite to this gluon is therefore the same for both sets.
The two gluons in the smallest set are opposite in its rest frame.
Thus the sum telescopes, giving the exact identities at any gap
\begin{equation}
\label{eq:telescope}
\begin{gathered} X_i(\{i,\dots,k\})=X_i(\{i{+}1,\dots,k\}),\qquad X_{k-1}(\{k{-}1,k\})=\zeta_k,\\ \sum_A\delta_A=X_2(P)-\zeta_k=\frac{P^-}{q^*}-\frac{p_k^-}{p_{k\T}^*}=\delta_P. \end{gathered}
\end{equation}
The corresponding sum for the incoming cluster gives $\delta_Q$, so the double sum of products is $\rho=\delta_P^*\delta_Q$.

The first power~\eqref{eq:main} agrees with the soft limit in a cluster of at least three gluons when the soft gluon is not next to the gap in the color order.
The amplitude factorizes into a soft factor and the amplitude for the process with one fewer gluon.
Loop corrections to the soft factor depend only on invariants of the soft gluon and its two color-adjacent gluons.
None of these gluons belongs to the other cluster, so the logarithm of the soft factor cancels in the double difference.
At any gap $D$ thus reduces to the double discontinuity for the process with one fewer gluon.
At a large gap Eq.~\eqref{eq:main} gives the first power of $D$ for this process.
Taking the large-gap limit first gives~\eqref{eq:main}, whose coefficients, including $b$, are independent of the number of gluons.
The soft limit then reduces the numbers in~\eqref{eq:numbers} to those of the process with one fewer gluon.
Both orders of limits therefore give the same first power of $D$.

\section{Method and precision of the comparisons}
\label{app:method}

We evaluate $D$ from the published two-loop functions by continuation to the two sides of each cut.
The remainders for four gluons with a colorless particle in Sec.~\ref{sec:comparison} combine iterated integrals of $d\log$ of letters that depend on six invariants and occur in two-loop integrals with one massive and four massless external particles and massless internal lines~\cite{Abreu:2023rco}.
We integrate in the space of these invariants in double-double arithmetic, with a working precision of about 32 decimal digits and $\setNodes$ Gauss-Legendre nodes per panel.
We subdivide each panel until half its length times the logarithmic derivative of each letter is below $\setStep$, omitting the pole at the base point of the path for any letter that vanishes there.
The path goes from the base point through a region of positive imaginary parts in all channels to negative $P^2$ and $Q^2$.
All other planar invariants there are negative for one incoming and one outgoing cluster.
We also compare the results for two outgoing clusters, for which these invariants are positive and retain their $+i0$.
We continue each squared mass in turn to its positive value, passing above or below zero.
Both orders give the same values.
We obtain the limiting coefficients of $\rho_H$ and $\rho_H^*$ from three energies $P^+Q^-$ in successive ratios of $\setRatio$, starting at $\setEnergy$ in units where the squared masses are of order unity.

The QCD amplitude~\cite{DeLaurentis:2026brm} is expanded in $\alpha_s/(2\pi)$ with separate powers of $N_c$ and $n_f$.
Let $R_0$ be the tree amplitude and $R_1$ and $R_2$ the finite remainders at one and two loops.
At fixed $n_f/N_c$ these remainders are the coefficients of the first and second powers of $N_c\alpha_s/(2\pi)$, respectively.
Since $N_c\alpha_s/(2\pi)=2a$, the logarithmic coefficient $R_2/R_0-\frac12(R_1/R_0)^2$ enters $L_2$ with a factor of~4.
The choice of the $\overline{\rm MS}$ coupling and the infrared pole subtraction drop out of $D$.
The two-loop functions are coefficients of $a^2$ and enter $L_2$ with a factor of unity both for the maximally supersymmetric form factor~\cite{Guo:2024bsd} and for the remainder functions given by the differential~\cite{Golden:2013lha} and symbol~\cite{Caron-Huot:2011zgw} for any number of gluons.
The two-loop remainder functions are invariant under reflection of the momenta for any number of gluons~\cite{Golden:2013lha}.
Complex conjugation of $D$ amounts to this reflection when the only positive planar invariants are energies inside the clusters ($P^2$ and $Q^2$ for six gluons).
$D$ is therefore real in the maximally supersymmetric theory throughout this region, which includes every sufficiently large gap between one incoming and one outgoing cluster.
Reflection followed by complex conjugation preserves $D$ and each letter of the symbol, while $i\pi$ times the logarithm of a letter changes sign up to a constant.
Thus $D$ contains none of the momentum-dependent terms with a factor $i\pi$ that a symbol omits.
The published results count all momenta as outgoing, so we reverse the signs of all incoming momenta.

All comparisons agree within $\diffSeven$.
Differences are absolute for the coefficients and~\eqref{eq:six}.
We use units of $2|\rho|$ for seven and eight gluons and relative differences for the symbol, each at the largest gap tested.
The comparison for four gluons with a colorless particle concerns the coefficients of $\rho_H$ and $\rho_H^*$ in~\eqref{eq:colorless}.
We compare them in both theories, in QCD at each power of $n_f/N_c$.
The comparison of amplitudes with a colorless particle covers one incoming and one outgoing cluster and also two outgoing clusters.
For two outgoing clusters Eq.~\eqref{eq:colorless} holds by analytic continuation, and the published functions test it there too.
For gluon amplitudes we take two negative helicities in the maximally supersymmetric theory.
We compare~\eqref{eq:six} with the double discontinuity of the six-gluon remainder function~\cite{Goncharov:2010jf}.
Its differential equations give the continuation to both sides of each cut at gaps from 0 to~5.
For this comparison we choose momenta for which $P^2$ and $Q^2$ are the only positive planar invariants.

We compare $D$ from the published two-loop differential~\cite{Golden:2013lha} for seven and eight gluons with $2\Re\rho$ at gaps from 4 to~10.
All energies of a cluster turn once around zero together during integration.
The comparison includes the $\nSeven$ sets of momenta, out of $\nDrawn$ sets drawn at random, that satisfy two conditions.
During each turn no planar invariant other than the energies of that cluster goes around zero, and no planar invariant comes close to zero.
The second condition is that a path for the integration was found.
Both conditions concern the momenta alone and are applied before $D$ is computed.
We compare the momentum derivatives of $D$ from the symbol for six to ten gluons~\cite{Caron-Huot:2011zgw} with those of $2\Re\rho$ at gaps up to~14.
The QCD symbols at maximal weight~\cite{Carrolo:2025agz,Carrolo:2026qpu} in Sec.~\ref{sec:comparison} assume that four-dimensional leading singularities give all prefactors of the infrared-finite part.
We find a correction to the first power falling as $e^{-2Y}$ without a factor of $Y$, with $b$ for the Higgs boson amplitude~\cite{DeLaurentis:2026brm} at gaps from 5 to~10 and without $b$ for six, seven and eight gluons.

The published functions in the comparisons for six or more gluons do not contain the term with $b$, so we test it by summing numerically over the states of~\eqref{eq:states} in which all gluons of both clusters scatter.
The sum uses the tree amplitudes on the cuts for clusters of $2+2$, $3+3$, $2+4$ and $4+3$ gluons, with the number of gluons in the outgoing cluster first.
The comparison covers the maximally supersymmetric theory and QCD with and without quarks.
We take from the derivation the unitarity relation~\eqref{eq:unitarity}, the restriction to gluons in states without a common pair (App.~\ref{app:states}) and the four-dimensional limit (App.~\ref{app:epsilon}).
We compare the sum with the summand of~\eqref{eq:sets} for $A=P$ and $B=Q$, which includes both the term without $b$ and the term with $b$.
The difference in units of $|\rho_{AB}|$ decreases from $Y=8$ to $Y=12$, where it lies within the common precision stated above.

\providecommand{\href}[2]{#2}\begingroup\raggedright\endgroup

\end{document}